\documentclass[journal]{IEEEtran}
\usepackage[T1]{fontenc}
\usepackage[utf8]{inputenc}
\usepackage{amsmath,amssymb,graphicx,booktabs,textcomp}
\usepackage{microtype}
\usepackage[hidelinks]{hyperref}
\begin{document}
\title{Data-Driven Risk Assessment of Software Modifications Using Adaptive Status Scoring}
\author{Naveen Kumar Kancham, Senior Member, IEEE\protect\\ \small Data and AI Engineering Lead\\
Ashburn, Virginia, USA\\
naveen.kancham@ieee.org}
\maketitle
\begin{abstract}Software modifications can introduce vulnerabilities and impair recovery even when conventional performance indicators remain within operational limits. Motivated by US Patent 12443725 B2, this study operationalizes application status as a composite of latency, error rate, recovery duration and predicted vulnerability burden. A criticality-dependent decision threshold is evaluated using 1,200 simulated releases across six scenarios, with 36,000 post-release observations and a separate synthetic training set of 2,000 releases. The adaptive method achieves 80.88\% recall, 91.00\% precision and a median detection delay of five minutes, compared with 50\% recall and nine minutes for static monitoring. A univariate maximum standardized-deviation comparator achieves higher recall but incurs a 38.50\% false-positive rate versus 16.00\% for the adaptive method. A fixed composite threshold achieves a slightly higher F1 score than the adaptive variant. These findings characterize trade-offs rather than establish universal superiority. The simulation provides a controlled preliminary evaluation; validation against real deployments remains necessary.

\end{abstract}
\begin{IEEEkeywords}Software evolution, observability, vulnerability prediction, resilience, change impact analysis, risk assessment.
\end{IEEEkeywords}

\section{Introduction}

Modular software evolution allows for frequent delivery but introduces a degree of uncertainty about the consequences of a change. A release might maintain response time objectives at the expense of increased security exposure or longer recovery times. A monitoring policy which looks at the individual service metrics may therefore not be a good indicator of the overall risk of a change. The patent in {[}1{]} is about comparing the application state before and after a change, taking into account the vulnerability estimates and the recovery time, and then adjusting the permissible state change accordingly based on the application context. This paper looks at one very simple way of implementing that concept rather than attempting to implement all of the patent claims.

The research questions are: RQ1: Does composite scoring pick up on harmful releases that would have been missed by static thresholds? RQ2: What are the trade-offs in terms of detection and false alerts relative to the standard monitoring approach? RQ3: Does criticality-dependent thresholding perform better than a fixed composite threshold? The contributions are an explicit scoring rule, a controlled synthetic benchmark and an assessment of the various failure modes. The novelty relative to the existing literature is in the selection of a particular combination of security and recovery indicators with criticality-dependent decision rules (priority or uniqueness of the approach is not claimed by the limited literature review that has been carried out).

\section{Related Work}

FUNNEL {[}2{]} looks at release impact assessment via time series analysis and difference in differences to separate out the impact of a release from the impact of any concurrent changes. Roots {[}3{]} looks at performance anomalies and bottlenecks in cloud applications. ServiceAnomaly {[}4{]} uses a combination of tracing and profiling signals to characterize the behavior of microservices. Another route to identifying anomalous execution is via a distributed tracing and NLP approach {[}5{]}. Recent microservice surveys {[}6,7{]} detail the difficulties of dealing with heterogeneous telemetry and diagnosis. These studies all point to the value of a multivariate assessment, though the current experiment is specifically focused on a joint security and resilience score and the effect of application specific tolerance. Unlike FUNNEL, this design has no contemporaneous untreated control and so cannot establish any causal attribution in production.

\subsection{Change assessment and telemetry}

Change impact analysis is about the propagation of changes across service boundaries rather than simply the detection of anomalous measurements. The context for this distinction is provided by recent work on microservice change impact and failure diagnosis {[}8, 11, 12{]}. The wider methodological context is provided by the classical anomaly detection and fault localization literature {[}39, 40, 41{]}. In this work the release is the unit of analysis and we are not evaluating a service dependency graph or a code level localization algorithm.

TraceGra, LMGD and the various multimodal diagnosis approaches {[}13, 20, 14, 15{]} are all examples of different ways of representing operational evidence. TrinityRCL and MicroIRC {[}16, 9{]} are concerned with more fine-grained localisation. MicroNet, DyCause and CausalRCA {[}17, 18, 22{]} are all relevant in the context of diagnosis following an alert. The work on dynamic graph embeddings and holistic observability {[}23, 24{]} is indicative of the desire to preserve service relationships in a future deployment. Heterogeneous data and transformer based localization {[}25, 26{]} are other areas of interest. DeLag {[}19{]} is particularly relevant to the issue of latency degradation and federated detection {[}21{]} is relevant to a different kind of deployment constraint. None of these approaches are implemented as comparators in this experiment and their published results are not directly comparable to the synthetic release level metrics.

\subsection{Security evidence and predictive validity}

Vulnerability prediction research covers dataset construction, release level prediction and commit level detection {[}27,28,29,35{]}. The quality of the dataset and the choice of patch {[}36{]} will have an impact on the quality of the labels. Cross project transfer and defect prediction {[}33,38{]} point to the need to evaluate generalization beyond the training distribution. Prediction, categorization and localization {[}30{]} are different from severity estimation {[}34{]} and a predicted count in no way replaces exploitability or impact. Vulnerability nets and explanation based approaches {[}37,31,32{]} point to the importance of keeping the evidence that a reviewer can look at. The intrusion detection benchmark in {[}10{]} is one possible external validation setting, albeit with very different labels and task to that used here.

The research gap we\textquotesingle re looking at here is very narrow indeed: does a simple release level policy (combining operational deviations with a vulnerability proxy) provide any useful trade-offs under the kind of controlled variations we\textquotesingle re looking at? The literature doesn\textquotesingle t suggest that this particular combination is in any way novel and we\textquotesingle re not claiming it to be superior to the more modern graph or neural methods.

\section{Application Scenario and Research Design}

Consider a hypothetical banking transaction service where the validation module has been upgraded to add in further dependency calls and validation rules. The potential outcomes of this would be slower requests, errors, longer recovery times and potentially more vulnerabilities. No real banking application is actually deployed or tested. Each release is represented by the generated telemetry and the recovery time is taken as a simulated recovery probe measurement rather than actual recovery time. In a real production environment you\textquotesingle d get that figure from a controlled recovery test or from an incident, you wouldn\textquotesingle t just assume it was always available.

The benchmark has six equally represented scenarios: healthy release, benign workload increase, latency regression, recovery regression, security regression and combined regression (the last four being by definition harmful). Half of each scenario is of high criticality. All the methods are looking at the same set of release records. Each release has 60 baseline observations and 30 post-change observations at one minute intervals. The baselines have mean (120, 0.4, 20) and std dev (10, 0.08, 3) for latency, error \% and recovery duration respectively. Independent Gaussian draws are used (negative values are not clipped). This is a very simplistic model of real telemetry distributions.

\section{Reference Architecture}

Figure 1 separates the conceptual enterprise architecture from the scoring components that are actually exercised by the simulation. A release identifier links the change manifest to the pre- and post-change evidence. The deployment pipeline outputs the version and the component that has been affected. An instrumentation layer is responsible for collecting the latency and error measurements, the recovery probes and the security features. A baseline store is used to freeze the reference statistics prior to deployment so that any regression is not absorbed into the reference distribution. The vulnerability model uses the release attributes to estimate the count proxy. The policy registry provides the application criticality and the threshold. The scoring engine takes all of these inputs, applies the persistence rule and the decision interface then presents the evidence and a recommendation to the operator. The actual rollback is not part of the experiment.

\begin{figure*}[!t]
\centering\includegraphics[width=.92\textwidth]{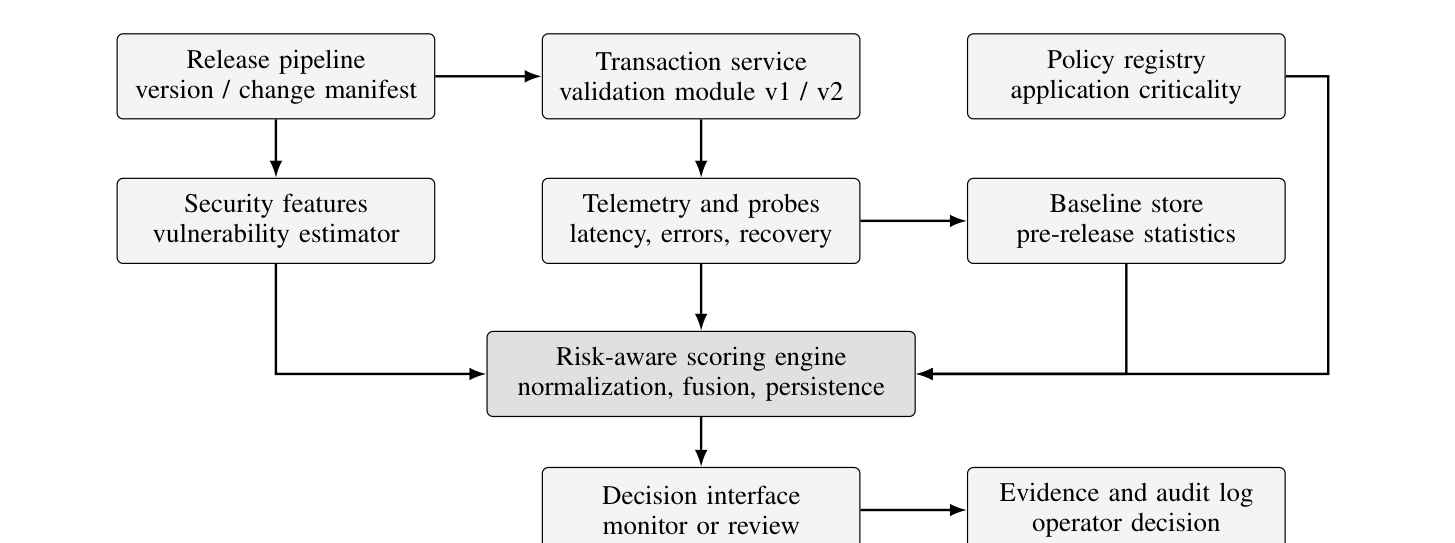}
\par\small Fig 1. Conceptual release assurance architecture. The simulation exercises produced the telemetry, the baseline stats, the vulnerability estimation, the scoring and the alert decisions.
\end{figure*}

\subsection{Operational interfaces}

A Production Evidence Record should contain the Release ID, Application ID, Observation Timestamp, Metric Units, Baseline Version and Model Version. Observations that are missing should be differentiated from healthy observations and stale security scans should be surfaced rather than simply replaced by a zero. Baseline windows should be matched to the workload and time of day where possible. A separate control cohort would be useful in order to differentiate the effect of a release from the effect of external workload changes. These are proposed interface safeguards and are not in any way measured by the current simulation.

\subsection{Decision policy and auditability}

The score is decomposable into four components which enables an operator to see which of the inputs led to an alert. The decision record should contain those four components, the threshold, the two qualifying windows and the policy version. A security guardrail could be used to override the composite score in the case where there are independently confirmed critical findings. That guardrail is a future extension and not part of the reported algorithm. The architecture is deliberately structured to separate detection from authorization to roll back as an alert in itself does not establish causality.

\section{Methodology}

\subsection{Vulnerability estimation}

Three normalized release attributes represent dependency change, code churn and scan findings. For 2,000 independent synthetic training examples, each attribute is sampled uniformly on {[}0,1{]}. Counts are drawn from a Poisson distribution with log mean \(- 1 + 0.7x_{1} + 0.8x_{2} + 1.1x_{3}\). A regularized Poisson regression with penalty 0.01 estimates the expected count \(\widehat{v} = exp\left( \beta_{0} + \beta^{T}x \right)\). Fitted coefficients are approximately \(( - 0.939,0.702,0.691,1.050)\) including the intercept. Test attributes are sampled on {[}0.65,1{]} for security and combined scenarios and {[}0,0.35{]} otherwise. This separation favors vulnerability-aware methods and does not constitute external predictive validation. The model predicts a count proxy, not exploitability or confirmed vulnerabilities.

\subsection{Status scoring}

Let \(\mu_{j}\) and \(s_{j}\) denote the sample mean and standard deviation of the baseline for indicator \(j\). Define the adverse standardized deviation

\[z_{jt} = max\left( 0,\left( x_{jt} - \mu_{j} \right)/s_{j} \right).\]

The degradation score is

\[\begin{aligned}D_{t} &= .25\min\left( z_{1t},8 \right) + .15\min\left( z_{2t},8 \right) \\ &\quad + .35\min\left( z_{3t},8 \right) + .25\widehat{v}.\end{aligned}\]

The score is a baseline-relative operational proxy for absolute vulnerability contribution; it is not a literal pre/post difference in vulnerability counts. The threshold is 1.35 for high-criticality releases and 1.65 otherwise. An alert is issued after two consecutive exceedances. The fixed comparator is 1.50. Weights and thresholds are illustrative design choices, not probabilities optimized or calibrated independently. Criticality is a policy input, not a learned variable.

\subsection{Comparators and generation}

Static monitoring flags latency above 180 ms, error percentage above 1, or recovery above 40 s. Standardized monitoring flags any \(z_{j} > 3\) or \(\widehat{v} > 2\). All comparators use the same two-window persistence rule. The fixed composite comparator isolates the effect of changing the threshold policy while retaining the same score.

Injected mean shifts at full ramp

\begin{center}
\small\setlength{\tabcolsep}{3pt}
\begin{tabular}{lrrr}
\toprule
Scenario & ms & error pp & s \\
\midrule
Healthy & 0 & 0 & 0 \\
Workload & 25 & .05 & 0 \\
Latency & 65 & .30 & 4 \\
Recovery & 10 & .10 & 25 \\
Security & 0 & 0 & 0 \\
Combined & 30 & .20 & 10 \\
\bottomrule
\end{tabular}
\end{center}

For minute index \(t = 0,\ldots,29\), the shift is multiplied by \(\min\left( 1,(t + 1)/10 \right)\)Observations are taken around the estimated baseline plus this shift using the original noise scales. Security-only degradation is captured solely via the release attributes. Random seed 12443725 is used. Release labels are scenario labels, not actual observed failures. Detection is assessed on a per-release basis (i.e. any qualifying alert is a positive). Delay is the zero-based index of the second consecutive exceedance, given that a harmful release has been detected. Precision, recall, F1 and false positive rate are all calculated in the standard way for a binary classification problem.

\section{Results}

Release-level detection performance (percent except delay)

\begin{center}
\small\setlength{\tabcolsep}{3pt}
\begin{tabular}{lrrrrr}
\toprule
Method & P & R & F1 & FPR & Delay \\
\midrule
Static & 100 & 50 & 66.67 & 0 & 9 \\
Standardized & 83.86 & 100 & 91.22 & 38.5 & 1.5 \\
Fixed & 93.52 & 79.38 & 85.87 & 11 & 5 \\
Adaptive & 91.00 & 80.88 & 85.64 & 16 & 5 \\
\bottomrule
\end{tabular}
\end{center}

Scenario alert rates (percent)

\begin{center}
\small\setlength{\tabcolsep}{3pt}
\begin{tabular}{lrrrr}
\toprule
Scenario & Static & Std. & Fixed & Adaptive \\
\midrule
Healthy & 0 & 0 & 0 & 0 \\
Workload & 0 & 77 & 22 & 32 \\
Latency & 100 & 100 & 100 & 100 \\
Recovery & 100 & 100 & 100 & 100 \\
Security & 0 & 100 & 17.5 & 23.5 \\
Combined & 0 & 100 & 100 & 100 \\
\bottomrule
\end{tabular}
\end{center}

RQ1: The adaptive method picks up 647 of the 800 harmful releases (compared to 400 with static monitoring) and flags 64 of the 400 benign releases (as opposed to zero with static monitoring). The gain is due to the combination of degradation and a few security only cases. RQ2: Standardized monitoring picks up all the harmful releases but flags 154 of the benign ones. The adaptive rule reduces that by 90 alerts (at the cost of 153 harmful releases not being detected). The delay is conditional on detection and so cannot be considered in isolation from recall. RQ3: Relative to the fixed scoring, the adaptive scoring picks up 12 additional harmful releases and generates 20 additional false alerts. Its F1 is slightly worse. These results do not demonstrate that adaptive thresholding leads to any improvement in overall classification quality.

\section{Discussion}

A composite status score can identify multiple moderate deviations that do not individually breach static limits. However, averaging can mask a severe, isolated security signal. A practical extension would be to introduce a separately calibrated security guardrail and assess its incremental effect on held-out data. Criticality-dependent thresholds should be justified by explicit costs of missed incidents and unnecessary rollbacks, not by F1 alone. For example, a false negative may cost more in a customer-facing service, but a lower threshold can also disrupt otherwise healthy releases. No rollback outcomes are simulated here. A production system should route uncertain cases to human review and require independent evidence before taking irreversible actions.

\subsection{Illustrative decision economics}

The observed confusion counts permit a simple cost comparison without claiming monetary savings. Let \(c_{M}\) denote the cost of a missed harmful release and \(c_{A}\) the cost of a false alert. Relative to fixed scoring, the adaptive policy avoids 12 misses while introducing 20 false alerts. Under a constant per-event cost model, the adaptive policy is preferable only when \(c_{M}/c_{A} > 20/12\). Relative to standardized monitoring, it introduces 153 misses while avoiding 90 false alerts; it is preferable only when \(c_{M}/c_{A} < 90/153\). These comparisons use the balanced synthetic scenario distribution and ignore detection delay and incident severity. They illustrate why no single threshold policy is universally optimal. Actual business costs and prevalence must be estimated independently.

\section{Threats to Validity}

Internal validity is constrained by the generator\textquotesingle s direct link between scenario and features, the use of a single random seed, uncalibrated thresholds and the absence of an independent threshold selection set. Construct validity is limited by the use of the predicted vulnerability count and the simulated recovery metrics as proxies for actual security and resilience. External validity is limited by the use of independent Gaussian noise, fixed ramp shapes, balanced scenario frequencies and the absence of any actual deployment telemetry. No uncertainty intervals, significance tests, runtimes or real world causal effects are claimed. Future work should look at multiple seeds, correlated and heavy tailed telemetry, realistic incident prevalence, threshold sensitivity, public benchmark data and controlled canary deployments. A contemporaneous control would help to separate out workload effects from modification effects.

\section{Conclusion}

This initial simulation takes the various concepts of the granted patent and turns them into a tangible release assessment policy. The composite scoring does a better job in terms of recall than a static threshold, but the adaptive threshold doesn\textquotesingle t outperform fixed scoring or standardized monitoring. Security only detection is still a significant constraint. Further independent validation and risk/cost calibration are required prior to any operational use or for any strong claims of generalization.

\section{Data Availability and Disclosure}

The data were generated using the distributions and parameters as described in the study design. No proprietary data were used. The named author is the inventor of the patent referenced and it is assigned to Capital One Services LLC. The author acknowledges the use of generative artificial intelligence tools to assist with language refinement, grammar and overall readability during the preparation of this manuscript.

\section*{References}
\begingroup\footnotesize

\noindent\hangindent=1.6em\hangafter=1 [1] N. K. Kancham, ``Assessing status changes caused by modifications to software applications,'' US Patent 12 443 725 B2, Oct. 14, 2025.

\noindent\hangindent=1.6em\hangafter=1 [2] S. Zhang et al., ``FUNNEL: Assessing software changes in web-based services,'' IEEE Transactions on Services Computing, vol. 11, no. 1, 2018.

\noindent\hangindent=1.6em\hangafter=1 [3] H. Jayathilaka, C. Krintz, and R. Wolski, ``Detecting performance anomalies in cloud platform applications,'' IEEE Transactions on Cloud Computing, vol. 8, no. 3, pp. 764--777, 2020, doi: 10.1109/TCC.2018.2808289.

\noindent\hangindent=1.6em\hangafter=1 [4] ``ServiceAnomaly: An anomaly detection approach in microservices using distributed traces and profiling metrics,'' Journal of Systems and Software, vol. 209, 111917, 2024, doi: 10.1016/j.jss.2023.111917.

\noindent\hangindent=1.6em\hangafter=1 [5] I. Kohyarnejadfard et al., ``Anomaly detection in microservice environments using distributed tracing data analysis and NLP,'' Journal of Cloud Computing, vol. 11, art. 25, 2022, doi: 10.1186/s13677-022-00296-4.

\noindent\hangindent=1.6em\hangafter=1 [6] L. M. Barata et al., ``Anomaly detection and root-cause identification in microservices: A survey,'' Cluster Computing, vol. 29, art. 309, 2026, doi: 10.1007/s10586-026-06095-9.

\noindent\hangindent=1.6em\hangafter=1 [7] ``Observability in microservices: An in-depth exploration of frameworks, challenges, and deployment paradigms,'' IEEE Access, vol. 13, pp. 72011--72039, 2025, doi: 10.1109/ACCESS.2025.3562125.

\noindent\hangindent=1.6em\hangafter=1 [8] Change impact analysis in microservice systems: A systematic literature review, \emph{Journal of Systems and Software}, 2025, doi: 10.1016/j.jss.2024.112241.

\noindent\hangindent=1.6em\hangafter=1 [9] MicroIRC: Instance-level root cause localization for microservice systems, \emph{Journal of Systems and Software}, 2024, doi: 10.1016/j.jss.2024.112145.

\noindent\hangindent=1.6em\hangafter=1 [10] Evaluating intrusion detection for microservice applications: Benchmark, dataset, and case studies, \emph{Journal of Systems and Software}, 2024, doi: 10.1016/j.jss.2024.112142.

\noindent\hangindent=1.6em\hangafter=1 [11] J. Soldani and A. Brogi, Anomaly detection and failure root cause analysis in (micro) service-based cloud applications: A survey, \emph{ACM Computing Surveys}, 2022, doi: 10.1145/3501297.

\noindent\hangindent=1.6em\hangafter=1 [12] S. Zhang et al., Failure diagnosis in microservice systems: A comprehensive survey and analysis, \emph{ACM Transactions on Software Engineering and Methodology}, 2025, doi: 10.1145/3715005.

\noindent\hangindent=1.6em\hangafter=1 [13] J. Chen et al., TraceGra: A trace-based anomaly detection for microservice using graph deep learning, \emph{Computer Communications}, 2023, doi: 10.1016/j.comcom.2023.03.028.

\noindent\hangindent=1.6em\hangafter=1 [14] S. Zhang et al., Robust failure diagnosis of microservice system through multimodal data, \emph{IEEE Transactions on Services Computing}, 2023, doi: 10.1109/TSC.2023.3290018.

\noindent\hangindent=1.6em\hangafter=1 [15] H. Liu et al., UAC-AD: Unsupervised adversarial contrastive learning for anomaly detection on multi-modal data in microservice systems, \emph{IEEE Transactions on Services Computing}, 2024, doi: 10.1109/TSC.2024.3411481.

\noindent\hangindent=1.6em\hangafter=1 [16] S. Gu et al., TrinityRCL: Multi-granular and code-level root cause localization using multiple types of telemetry data in microservice systems, \emph{IEEE Transactions on Software Engineering}, 2023, doi: 10.1109/TSE.2023.3241299.

\noindent\hangindent=1.6em\hangafter=1 [17] J. Yang et al., MicroNet: Operation aware root cause identification of microservice system anomalies, \emph{IEEE Transactions on Network and Service Management}, 2024, doi: 10.1109/TNSM.2024.3387552.

\noindent\hangindent=1.6em\hangafter=1 [18] Y. Pan et al., DyCause: Crowdsourcing to diagnose microservice kernel failure, \emph{IEEE Transactions on Dependable and Secure Computing}, 2023, doi: 10.1109/TDSC.2022.3233915.

\noindent\hangindent=1.6em\hangafter=1 [19] L. Traini and V. Cortellessa, DeLag: Using multi-objective optimization to enhance the detection of latency degradation patterns in service-based systems, \emph{IEEE Transactions on Software Engineering}, 2023, doi: 10.1109/TSE.2023.3266041.

\noindent\hangindent=1.6em\hangafter=1 [20] X. Liu et al., LMGD: Log-metric combined microservice anomaly detection through graph-based deep learning, \emph{IEEE Access}, 2024, doi: 10.1109/ACCESS.2024.3481676.

\noindent\hangindent=1.6em\hangafter=1 [21] M. Raeiszadeh et al., Asynchronous real-time federated learning for anomaly detection in microservice cloud applications, \emph{IEEE Transactions on Machine Learning in Communications and Networking}, 2025, doi: 10.1109/TMLCN.2025.3527919.

\noindent\hangindent=1.6em\hangafter=1 [22] R. Xin et al., CausalRCA: Causal inference based precise fine-grained root cause localization for microservice applications, \emph{Journal of Systems and Software}, 2023, doi: 10.1016/j.jss.2023.111724.

\noindent\hangindent=1.6em\hangafter=1 [23] H. Cheng et al., DGERCL: A dynamic graph embedding approach for root cause localization in microservice systems, \emph{IEEE Transactions on Services Computing}, 2024, doi: 10.1109/TSC.2024.3437742.

\noindent\hangindent=1.6em\hangafter=1 [24] Y. Han et al., Holistic root cause analysis for failures in cloud-native systems through observability data, \emph{IEEE Transactions on Services Computing}, 2024, doi: 10.1109/TSC.2024.3478759.

\noindent\hangindent=1.6em\hangafter=1 [25] Y. Xu et al., Heterogeneous data-driven failure diagnosis for microservice-based industrial clouds toward consumer digital ecosystems, \emph{IEEE Transactions on Consumer Electronics}, 2024, doi: 10.1109/TCE.2023.3337351.

\noindent\hangindent=1.6em\hangafter=1 [26] J. Wang et al., Multilayered fault detection and localization with transformer for microservice systems, \emph{IEEE Transactions on Reliability}, 2024, doi: 10.1109/TR.2024.3356717.

\noindent\hangindent=1.6em\hangafter=1 [27] Software vulnerability prediction: A systematic mapping study, \emph{Information and Software Technology}, 2023, doi: 10.1016/j.infsof.2023.107303.

\noindent\hangindent=1.6em\hangafter=1 [28] VALIDATE: A deep dive into vulnerability prediction datasets, \emph{Information and Software Technology}, 2024, doi: 10.1016/j.infsof.2024.107448.

\noindent\hangindent=1.6em\hangafter=1 [29] F. Lomio et al., Just-in-time software vulnerability detection: Are we there yet?, \emph{Journal of Systems and Software}, 2022, doi: 10.1016/j.jss.2022.111283.

\noindent\hangindent=1.6em\hangafter=1 [30] Making vulnerability prediction more practical: Prediction, categorization, and localization, \emph{Information and Software Technology}, 2024, doi: 10.1016/j.infsof.2024.107458.

\noindent\hangindent=1.6em\hangafter=1 [31] Graph-based explainable vulnerability prediction, \emph{Information and Software Technology}, 2025, doi: 10.1016/j.infsof.2024.107566.

\noindent\hangindent=1.6em\hangafter=1 [32] Human-understandable explanation for software vulnerability prediction, \emph{Journal of Systems and Software}, 2025, doi: 10.1016/j.jss.2025.112455.

\noindent\hangindent=1.6em\hangafter=1 [33] CSVD-TF: Cross-project software vulnerability detection with TrAdaBoost by fusing expert metrics and semantic metrics, \emph{Journal of Systems and Software}, 2024, doi: 10.1016/j.jss.2024.112038.

\noindent\hangindent=1.6em\hangafter=1 [34] A vulnerability severity prediction method based on bimodal data and multi-task learning, \emph{Journal of Systems and Software}, 2024, doi: 10.1016/j.jss.2024.112039.

\noindent\hangindent=1.6em\hangafter=1 [35] The anatomy of a vulnerability database: A systematic mapping study, \emph{Journal of Systems and Software}, 2023, doi: 10.1016/j.jss.2023.111679.

\noindent\hangindent=1.6em\hangafter=1 [36] Towards higher quality software vulnerability data using LLM-based patch filtering, \emph{Journal of Systems and Software}, 2025, doi: 10.1016/j.jss.2025.112581.

\noindent\hangindent=1.6em\hangafter=1 [37] Detecting security vulnerabilities with vulnerability nets, \emph{Journal of Systems and Software}, 2024, doi: 10.1016/j.jss.2023.111902.

\noindent\hangindent=1.6em\hangafter=1 [38] J. Pachouly et al., A systematic literature review on software defect prediction using artificial intelligence: Datasets, data validation methods, approaches, and tools, \emph{Engineering Applications of Artificial Intelligence}, 2022, doi: 10.1016/j.engappai.2022.104773.

\noindent\hangindent=1.6em\hangafter=1 [39] V. Chandola et al., Anomaly detection: A survey, \emph{ACM Computing Surveys}, 2009, doi: 10.1145/1541880.1541882.

\noindent\hangindent=1.6em\hangafter=1 [40] L. Akoglu et al., Graph based anomaly detection and description: A survey, \emph{Data Mining and Knowledge Discovery}, 2015, doi: 10.1007/s10618-014-0365-y.

\noindent\hangindent=1.6em\hangafter=1 [41] W. E. Wong et al., A survey on software fault localization, \emph{IEEE Transactions on Software Engineering}, 2016, doi: 10.1109/TSE.2016.2521368.

\endgroup
\end{document}